\pdfoutput=1
\documentclass[11pt,a4paper]{article}

\usepackage[T1]{fontenc}
\usepackage[utf8]{inputenc}
\usepackage[UKenglish]{babel}
\usepackage{lmodern}
\usepackage{microtype}
\usepackage[margin=1in]{geometry}
\usepackage{amsmath,amssymb,amsthm}
\usepackage{enumerate}
\usepackage{graphicx}
\usepackage[font=small,labelfont=bf]{caption}
\usepackage{float}
\usepackage{mathtools}
\usepackage[table]{xcolor}
\usepackage{booktabs}
\usepackage{tikz}
\usetikzlibrary{calc,arrows.meta}

\usepackage{pgfplots}
\pgfplotsset{compat=1.18}
\usepgfplotslibrary{groupplots}
\definecolor{my-red}{RGB}{244,67,54}
\definecolor{my-purple}{RGB}{156,39,176}
\definecolor{my-indigo}{RGB}{63,81,181}
\definecolor{my-blue}{RGB}{33,150,243}
\definecolor{my-teal}{RGB}{0,150,136}
\definecolor{my-green}{RGB}{76,175,80}
\definecolor{my-amber}{RGB}{255,193,7}
\definecolor{my-deep-orange}{RGB}{255,87,34}
\definecolor{my-brown}{RGB}{121,85,72}
\definecolor{my-grey}{RGB}{120,120,120}
\definecolor{my-blue-grey}{RGB}{96,125,139}
\definecolor{my-cyan}{RGB}{0,188,212}

\pgfdeclareplotmark{triangle down*}{%
  \pgfpathmoveto{\pgfqpointpolar{-90}{\pgfplotmarksize}}%
  \pgfpathlineto{\pgfqpointpolar{30}{\pgfplotmarksize}}%
  \pgfpathlineto{\pgfqpointpolar{150}{\pgfplotmarksize}}%
  \pgfpathclose
  \pgfusepathqfillstroke}
\pgfdeclareplotmark{star*}{%
  \pgfpathmoveto{\pgfqpointpolar{90}{\pgfplotmarksize}}%
  \pgfpathlineto{\pgfqpointpolar{126}{0.42\pgfplotmarksize}}%
  \pgfpathlineto{\pgfqpointpolar{162}{\pgfplotmarksize}}%
  \pgfpathlineto{\pgfqpointpolar{198}{0.42\pgfplotmarksize}}%
  \pgfpathlineto{\pgfqpointpolar{234}{\pgfplotmarksize}}%
  \pgfpathlineto{\pgfqpointpolar{270}{0.42\pgfplotmarksize}}%
  \pgfpathlineto{\pgfqpointpolar{306}{\pgfplotmarksize}}%
  \pgfpathlineto{\pgfqpointpolar{342}{0.42\pgfplotmarksize}}%
  \pgfpathlineto{\pgfqpointpolar{18}{\pgfplotmarksize}}%
  \pgfpathlineto{\pgfqpointpolar{54}{0.42\pgfplotmarksize}}%
  \pgfpathclose
  \pgfusepathqfillstroke}
\pgfdeclareplotmark{cross*}{%
  \pgfpathmoveto{\pgfqpoint{-0.35\pgfplotmarksize}{\pgfplotmarksize}}%
  \pgfpathlineto{\pgfqpoint{0.35\pgfplotmarksize}{\pgfplotmarksize}}%
  \pgfpathlineto{\pgfqpoint{0.35\pgfplotmarksize}{0.35\pgfplotmarksize}}%
  \pgfpathlineto{\pgfqpoint{\pgfplotmarksize}{0.35\pgfplotmarksize}}%
  \pgfpathlineto{\pgfqpoint{\pgfplotmarksize}{-0.35\pgfplotmarksize}}%
  \pgfpathlineto{\pgfqpoint{0.35\pgfplotmarksize}{-0.35\pgfplotmarksize}}%
  \pgfpathlineto{\pgfqpoint{0.35\pgfplotmarksize}{-\pgfplotmarksize}}%
  \pgfpathlineto{\pgfqpoint{-0.35\pgfplotmarksize}{-\pgfplotmarksize}}%
  \pgfpathlineto{\pgfqpoint{-0.35\pgfplotmarksize}{-0.35\pgfplotmarksize}}%
  \pgfpathlineto{\pgfqpoint{-\pgfplotmarksize}{-0.35\pgfplotmarksize}}%
  \pgfpathlineto{\pgfqpoint{-\pgfplotmarksize}{0.35\pgfplotmarksize}}%
  \pgfpathlineto{\pgfqpoint{-0.35\pgfplotmarksize}{0.35\pgfplotmarksize}}%
  \pgfpathclose
  \pgfusepathqfillstroke}

\tikzset{
  balancescheme/.style={mark=*,my-red,semithick,draw=black,every mark/.append style={mark size=2.5pt}},
  minuscheme/.style={mark=diamond*,my-amber,semithick,draw=black,every mark/.append style={mark size=3.2pt}},
  greedyscheme/.style={mark=pentagon*,my-teal,semithick,draw=black,every mark/.append style={mark size=2.8pt}},
  suffixfilter/.style={mark=square*,my-blue,semithick,draw=black,every mark/.append style={mark size=2.3pt}},
  zeroonescheme/.style={mark=triangle*,my-green,semithick,draw=black,every mark/.append style={mark size=3.2pt}},
  pigeonhole/.style={mark=triangle down*,my-brown,semithick,draw=black,every mark/.append style={mark size=3.2pt}},
  zeroonestarzero/.style={mark=pentagon*,my-purple,semithick,draw=black,every mark/.append style={mark size=2.8pt}},
  kianfar/.style={mark=star*,my-indigo,semithick,draw=black,every mark/.append style={mark size=3.2pt}},
  manbest/.style={mark=star*,my-teal,semithick,draw=black,every mark/.append style={mark size=3.2pt}},
  kucherovone/.style={mark=cross*,my-grey,semithick,draw=black,every mark/.append style={mark size=2.7pt}},
  kucherovtwo/.style={mark=cross*,my-cyan,semithick,draw=black,every mark/.append style={mark size=2.7pt}},
  gottliebreinert/.style={mark=triangle*,my-deep-orange,semithick,draw=black,every mark/.append style={mark size=3.2pt}},
}

\pgfplotsset{
  title style={yshift=-2pt, font=\bfseries\small, inner sep=0pt, text depth=0.25ex},
  major grid style={thin,dotted,color=my-blue-grey},
  minor grid style={thin,dotted,color=my-grey!45},
  ymajorgrids, xmajorgrids,
  every tick label/.append style={font=\small},
  every axis label/.append style={font=\small},
  legend cell align=left,
  scaled x ticks=false,
  scaled y ticks=false,
  every axis/.append style={
    line width=0.5pt,
    tick style={line cap=round, thin, major tick length=4pt, minor tick length=2pt},
  },
  xminorgrids, yminorgrids,
}

\newcommand{\err}{\mathit{err}}
\newcommand{\bal}{\mathit{bal}}
\newcommand{\shade}{\cellcolor{black!10}}

\usepackage[hidelinks]{hyperref}
\usepackage{aliascnt}
\usepackage[capitalise,noabbrev]{cleveref}

\theoremstyle{plain}
\newtheorem{theorem}{Theorem}[section]
\theoremstyle{definition}
\newaliascnt{definition}{theorem}
\newtheorem{definition}[definition]{Definition}
\aliascntresetthe{definition}
\newaliascnt{example}{theorem}
\newtheorem{example}[example]{Example}
\aliascntresetthe{example}

\title{Balance Schemes: Faster, Arbitrary-k Search Schemes for Approximate Pattern Matching}
\author{Lukas Nalbach\thanks{ORCID: \href{https://orcid.org/0009-0002-2839-2969}{0009-0002-2839-2969}}\\
  {\normalsize TU Dortmund University, Germany}\\
  {\normalsize \href{mailto:lukas.nalbach@tu-dortmund.de}{\texttt{lukas.nalbach@tu-dortmund.de}}}}
\date{}

\begin{document}
\maketitle

\begin{abstract}
  Search schemes (\cite{KST16} Kucherov et al., 2016) are the standard method to find all occurrences of a pattern with at most $k$ errors in a text with a bidirectional index (\cite{LLTWWY09} Lam et al., 2009; \cite{SOG12} Schnattinger et al., 2012).
  The simplest scheme is the pigeonhole scheme (\cite{LLTWWY09} Lam et al., 2009): the pattern is split into $k + 1$ parts, so that every occurrence has a part without errors, and for each part, there is a search in which this part is matched exactly and the other parts are matched with up to $k$ errors.
  In general, after each step of a search, the number of errors in the matched parts has to lie between a lower and an upper bound, and a scheme is lossless if every distribution of at most $k$ errors over the parts satisfies the bounds of one of its searches.
  The most optimized known schemes have small upper bounds: the \emph{minU} schemes (\cite{RDRF24j} Renders et al., 2024) for $k \le 7$ and greedily computed schemes (\cite{RDRF24} Renders et al., 2024) for $8 \le k \le 13$.
  For $k = 7$, the search trees of the minU scheme are ten times smaller than the search trees of the pigeonhole scheme (\cite{DFGKRR25} Depuydt et al., 2025).
  We present the \emph{balance scheme}, a search scheme with $k + 1$ parts and $k + 1$ searches for every $k$, and prove that it is lossless.
  Its bounds are tight: if any upper bound is decreased or any lower bound is increased, the scheme is no longer lossless.
  In the proof, we define the balance of an error distribution after the first $x$ parts as its number of errors in these parts minus $x$.
  For every distribution, let $r$ be the largest number such that the first $r$ parts contain more than $2r - 3$ errors.
  Among the parts $r, \dots, k + 1$, let $j$ be the first part after which the balance is minimal.
  We show that the search that starts with part $j$ accepts the distribution.
  In our experiments, we use the bidirectional r-index \texttt{Move-rb} and three repetitive texts of 56 to 86~GB.
  For $k > 13$, the balance scheme is on average 2.0 to 2.6 times faster for the Hamming distance and 1.6 to 2.9 times faster for the edit distance than the fastest of five other arbitrary-$k$ schemes that are proven lossless.
  For the edit distance, the balance scheme is up to 23.7 times faster.
\end{abstract}


\section{Introduction}
\label{sec:intro}

Given a text $T$, a pattern $P$ and a number $k$, approximate pattern matching asks for all substrings of $T$ that have Hamming or edit distance at most $k$ to $P$~\cite{Navarro01}.
With a bidirectional index of $T$, such as the bidirectional BWT~\cite{LLTWWY09,SOG12}, we can extend a string by one symbol to the left or to the right and determine whether the extended string occurs in $T$.
With such an index, we can enumerate by backtracking the substrings of $T$ that match a piece of $P$ with at most $k$ errors while we extend this piece symbol by symbol.
The enumerated strings form a tree, which we call the \emph{search tree}.
If $k$ errors are allowed already in the first symbols of $P$ that we match, however, we enumerate all substrings of $T$ within distance $k$ of these symbols; for the Hamming distance and $\ell$ such symbols over an alphabet of size $\sigma$, there can be up to $\sum_{i = 0}^{k} \binom{\ell}{i} (\sigma - 1)^i$ such substrings.

The simplest way to avoid this is the pigeonhole principle~\cite{LLTWWY09}.
If $P$ is split into $k + 1$ parts, every occurrence with at most $k$ errors has a part without errors.
The pigeonhole scheme therefore consists of $k + 1$ searches: in search $S_j$, part $j$ is matched without errors, and then the other parts are matched one by one, with up to $k$ errors in total.
Every occurrence has a part $j$ without errors, and the search $S_j$ finds this occurrence.
However, every search $S_j$ allows all $k$ errors already in the second part that $S_j$ matches.
In step 2, $S_j$ therefore extends each exact match of part $j$ by every string that has distance at most $k$ to the second part, if the extended string occurs in $T$.

Search schemes~\cite{KST16} generalize this approach.
In a search scheme, $P$ is split into parts, and several searches are executed.
In each search, the parts are matched in a fixed order, one part per step, such that the parts matched so far are contiguous in $P$.
After each step, the number of errors in the parts matched so far has to lie between a lower and an upper bound of the search; in the pigeonhole scheme, the upper bounds are $0$ in the first step and $k$ in all later steps.
The smaller the upper bounds of the first steps of a search, the fewer strings the search enumerates, but also the fewer occurrences the search finds: an occurrence with an error in the part that a search matches first is not found by this search if the search allows no error in this part.
A scheme therefore consists of several searches, and it is \emph{lossless} if every distribution of at most $k$ errors over the parts satisfies the bounds of at least one of its searches.

\subsection{Related Work}
Kucherov et al.~\cite{KST16} introduced search schemes and gave schemes with small upper bounds for small $k$.
For every $k$, they also gave lossless schemes with $k + 1$ and with $k + 2$ parts that minimize the critical string, the lexicographically largest sequence of upper bounds of the searches of a scheme.
Except for the schemes with $k + 1$ parts for even $k$, these schemes have $\Theta(k^2)$ searches.
Kucherov et al.\ measured only schemes for $2 \le k \le 4$, which they computed with a greedy algorithm.
Kianfar et al.~\cite{KPTLR17} used mixed integer linear programming to compute schemes that enumerate the smallest expected number of strings in a random text; they did so for the Hamming distance and up to $k = 4$ errors.
Renders et al.~\cite{RDRF24j} used integer linear programming to compute the minU schemes for up to $k = 7$; these schemes have $k + 1$ parts, $k + 1$ searches and lexicographically small upper bounds, and for $k = 7$, the computation takes many hours~\cite{DFGKRR25}.
For $8 \le k \le 13$, Renders et al.~\cite{RDRF24} computed schemes with small upper bounds with a greedy heuristic; we call these schemes the \emph{greedy schemes}, and the approximate pattern matching tool \texttt{Columba}~\cite{RDGF25} uses them.
For $k = 7$ and the Hamming distance, the search trees of the minU scheme are ten times smaller than the search trees of the pigeonhole scheme and four times smaller than the search trees of the 01 scheme~\cite{DFGKRR25}, which we describe below.

For larger $k$, the known lossless schemes are general constructions.
Like the pigeonhole scheme, the suffix filter of K{\"a}rkk{\"a}inen and Na~\cite{KN07} uses $k + 1$ parts; its search $S_j$ first matches the parts $j, j + 1, \dots, k + 1$, and for every $t$, the first $t$ of these parts may contain at most $t - 1$ errors.
The $01^*0$ seeds of Vroland et al.~\cite{VSBT16} use $k + 2$ parts.
A search scheme that directly simulates these seeds has $(k + 1)(k + 2)/2$ searches~\cite{DFGKRR25}, and Pockrandt~\cite{Poc19} derived the 01 scheme with $k + 2$ parts and $k + 1$ searches from the seeds.
Gottlieb and Reinert~\cite{GR25} construct schemes with $k + 1$ searches and $k + 2$ parts for every $k$ with a heuristic; we call these schemes the \emph{GR schemes}.
Gottlieb and Reinert checked for $k \le 15$ that the GR schemes are lossless, but gave no proof.
We checked with a constraint solver that the GR schemes are lossless for every $k \le 128$ that we measure (\cref{sec:experiments}).
Depuydt et al.~\cite{DFGKRR25} survey search schemes.

\subsection{Our Contribution and Techniques}
We present the \emph{balance scheme}, a search scheme with $k + 1$ parts $1, \dots, k + 1$ and $k + 1$ searches $S_1, \dots, S_{k + 1}$ for every $k$ (\cref{sec:scheme}).
Search $S_j$ matches the parts in the order $j, j - 1, \dots, 1, j + 1, \dots, k + 1$.
While it matches the parts $j, \dots, 1$, the $t$ parts matched so far may contain at most $t - 1$ errors for $t \le j/2$ and at most $j - 1$ errors for larger $t$.
While it matches the parts $j + 1, \dots, k + 1$, the parts $1, \dots, t$ must contain at least $t - j$ and at most $2t - 3$ errors after each step $t$.
The greedy schemes of Renders et al.~\cite{RDRF24} for $8 \le k \le 13$ match the parts in the same orders as the balance scheme; for odd $k$, this holds if we number the parts from right to left.
The greedy schemes have 69 searches in total.
We compare each of these searches with the search of the balance scheme that matches the parts in the same order.
For 44 searches, all upper bounds are equal.
For each of the other 25 searches, one or two upper bounds differ by 1.
The lower bounds differ for 56 of the 69 searches.
Our main result (\cref{thm:lossless}) is that the balance scheme is lossless for every $k$.
The GR schemes~\cite{GR25} are verified to be lossless for $k \le 15$ and for the values $k \le 128$ that we measure, but no proof for all $k$ is known.
Moreover, the bounds of the balance scheme are tight (\cref{thm:tightness}): if we decrease an upper bound or increase a lower bound, the scheme is no longer lossless.
The greedy heuristic of Renders et al.~\cite{RDRF24} changes a bound only if the scheme stays lossless.
Therefore, this heuristic changes no bound of the balance scheme.

\Cref{sec:prelim} defines search schemes.
\Cref{sec:scheme} defines the balance scheme, \cref{sec:proof} proves that it is lossless, and \cref{sec:tightness} shows that its bounds are tight.
The proof describes a distribution of errors by its balance: for every $x$, the balance after the first $x$ parts is the number of errors in these parts minus $x$.
Let $r$ be the largest number such that the first $r$ parts contain more than $2r - 3$ errors.
Among the parts $r, \dots, k + 1$, let $j$ be the first part after which the balance is minimal.
The proof shows that the search $S_j$ accepts the distribution.
In \cref{sec:experiments}, we use \texttt{Move-rb}~\cite{FN27} to compare the balance scheme with the minU and greedy schemes for $k \le 13$, with the pigeonhole scheme, the suffix filter and the 01 scheme, which are defined for every $k$, with the GR schemes, with the schemes of Kucherov et al.~\cite{KST16} that minimize the critical string, and with further schemes for small $k$.

\section{Preliminaries}
\label{sec:prelim}

Let the pattern $P$ be split into $p$ non-empty parts $P_1 P_2 \cdots P_p$.
We call an alignment of $P$ to a substring of $T$ with at most $k$ errors an \emph{occurrence} of $P$ with at most $k$ errors.
For an occurrence of $P$ and every part $i \in [1, p]$, let $f(i)$ be the number of errors of the alignment in part $i$; we call the function $f$ the \emph{distribution} of errors of the occurrence, so $f(1) + \dots + f(p) \le k$.
If the alignment inserts symbols of $T$ between two parts, we count these errors in one of the two parts.
We also call every other function $f$ from $[1, p]$ to the non-negative integers a distribution.

\begin{definition}[adapted from \cite{KST16}]\label{def:search}
  We call a triple $(\pi, L, U)$ of arrays of length $p$ with the following properties a \emph{search}.
  \begin{enumerate}[(a)]
    \item $\pi$ is a permutation of $[1, p]$, and for every $t \ge 2$, part $\pi[t]$ is adjacent to the parts $\pi[1], \dots, \pi[t - 1]$: $\pi[t] = \min \pi[1..t - 1] - 1$ or $\pi[t] = \max \pi[1..t - 1] + 1$.
    \item $L$ and $U$ are non-decreasing, and $0 \leq L[t] \le U[t] \leq k$ for every $t$.
  \end{enumerate}
  We say that the search \emph{accepts} a distribution $f$ if $L[t] \le f(\pi[1]) + \dots + f(\pi[t]) \le U[t]$ for every $t \in [1, p]$.
  We call a set of searches over the same parts a \emph{search scheme} for $k$ errors.
  It accepts $f$ if at least one of its searches accepts $f$, and we call it \emph{lossless} if it accepts every distribution $f$ with $f(1) + \dots + f(p) \le k$.
\end{definition}

In step $t$ of a search, we extend each string that we kept in step $t - 1$ by the symbols that are aligned to $P_{\pi[t]}$, and we keep the extended strings whose number of errors in the parts $\pi[1], \dots, \pi[t]$ lies in $[L[t], U[t]]$; the number of these symbols is $|P_{\pi[t]}|$ for the Hamming distance and can differ for the edit distance.

\begin{example}\label{ex:pigeonhole}
  The pigeonhole scheme for $k = 2$ has three parts and the three searches $S_j = (\pi_j, (0, 0, 0), (0, 2, 2))$ with $\pi_1 = (1, 2, 3)$, $\pi_2 = (2, 3, 1)$ and $\pi_3 = (3, 2, 1)$.
  The search $S_2$ accepts the distribution $f = (1, 0, 1)$, since the sums $f(2) = 0$, $f(2) + f(3) = 1$ and $f(2) + f(3) + f(1) = 2$ lie in $[0, 0]$, $[0, 2]$ and $[0, 2]$.
  The searches $S_1$ and $S_3$ reject $f$ in step $1$, since $f(1) = f(3) = 1 > 0$.
\end{example}

\section{The Balance Scheme}
\label{sec:scheme}

From now on, the pattern has $p = k + 1$ parts $1, \dots, p$.

\begin{definition}\label{def:balance-scheme}
  Let $k \ge 1$, and let $h_j = \lfloor j/2 \rfloor$.
  The \emph{balance scheme} for $k$ errors has the searches $S_1, \dots, S_p$, where $S_j$ matches the parts in the order $j, j - 1, \dots, 1, j + 1, \dots, p$.
  After step $t \le j$, the matched parts $j - t + 1, \dots, j$ may contain at most $t - 1$ errors if $t \le h_j$ and at most $j - 1$ errors otherwise, and the lower bound is $0$.
  After step $t > j$, the matched parts $1, \dots, t$ must contain at least $t - j$ and at most $\min(k, 2t - 3)$ errors.
\end{definition}

\begin{table}[h]
  \centering
  \caption{The balance scheme for $k = 3$ and $p = 4$; white/shaded cells = first/second phase.}
  \label{tab:balance}
  \small
  \begin{tabular}{@{}l*{4}{>{\centering\arraybackslash}p{30pt}}@{}}
    \toprule
    search & $t = 1$ & $t = 2$ & $t = 3$ & $t = 4$ \\
    \midrule
    $S_1$ & $[0, 0]$ & \shade$[1, 1]$ & \shade$[2, 3]$ & \shade$[3, 3]$ \\
    $S_2$ & $[0, 0]$ & $[0, 1]$ & \shade$[1, 3]$ & \shade$[2, 3]$ \\
    $S_3$ & $[0, 0]$ & $[0, 2]$ & $[0, 2]$ & \shade$[1, 3]$ \\
    $S_4$ & $[0, 0]$ & $[0, 1]$ & $[0, 3]$ & $[0, 3]$ \\
    \bottomrule
  \end{tabular}
\end{table}

\begin{figure}[b]
  \centering
  \includegraphics[width=\linewidth]{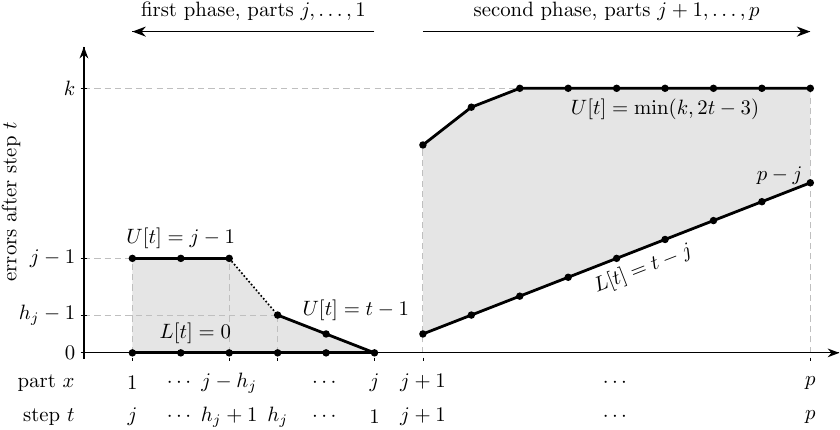}
  \caption{The bounds $L[t]$ and $U[t]$ of the search $S_j$ of the balance scheme. The shaded area depicts the allowed numbers of errors in the parts that $S_j$ has matched after step $t$. The dotted line marks where the upper bound jumps from $h_j - 1$ to $j - 1$.}
  \label{fig:bounds}
\end{figure}

We call the steps $t \le j$ of $S_j$ its \emph{first phase} and the steps $t > j$ its \emph{second phase}.
In the first half of the first phase, the upper bound is $0$ after the first step and increases by $1$ with each further step.
In the second phase, the upper bound increases by $2$ with each step, up to the maximum $k$.
\Cref{fig:bounds} shows the bounds of a search $S_j$ for any $k$ and $j$, and \cref{tab:balance} shows the balance scheme for $k = 3$, in which every case of the definition occurs.

\section{The Balance Scheme Is Lossless}
\label{sec:proof}

We show that for every distribution $f$ of at most $k$ errors, the balance scheme has a search $S_j$ that accepts $f$.
To choose $j$, we describe $f$ by its balance.

\begin{definition}\label{def:walk}
  For a distribution $f$ and $x \in [0, p]$, let $\err(x) = f(1) + \dots + f(x)$ be the number of errors in the parts $1, \dots, x$, and let the \emph{balance} be $\bal(x) = \err(x) - x$.
\end{definition}

We have $\bal(0) = 0$ and $\bal(i) = \bal(i - 1) + f(i) - 1$ for every part $i$, so the balance falls by at most one per part.
Since $f$ has at most $k = p - 1$ errors, $\bal(p) \le -1$.
For $0 \le x < y \le p$, the parts $x + 1, \dots, y$ contain
\begin{equation}\label{eq:block}
  \err(y) - \err(x) = \bal(y) - \bal(x) + (y - x)
\end{equation}
errors.
Hence, the $y - x$ parts $x + 1, \dots, y$ contain fewer than $y - x$ errors if and only if the balance after part $x$ is larger than the balance after part $y$:
\begin{equation}\label{eq:fewer}
  \err(y) - \err(x) \le y - x - 1 \Leftrightarrow \bal(x) > \bal(y).
\end{equation}

The bounds of a search $S_j$ are conditions on the balance.
After step $t > j$, the parts $1, \dots, t$ may contain at most $2t - 3$ errors, so a distribution with $\err(x) > 2x - 3$ can only be accepted by a search $S_j$ with $j \ge x$.
After step $t > j$, these parts must also contain at least $t - j$ errors; by \cref{eq:block}, this holds if $\bal(t) \ge \bal(j)$.
After step $t \le h_j$, the parts $j - t + 1, \dots, j$ may contain at most $t - 1$ errors; by \cref{eq:fewer}, this holds if and only if $\bal(j - t) > \bal(j)$.
After step $t \in [h_j + 1, j]$, these parts may contain at most $j - 1$ errors; this holds if $\bal(j) \le -1$, because then the parts $1, \dots, j$ contain at most $j - 1$ errors.

\begin{figure}[b]
  \centering
  \includegraphics{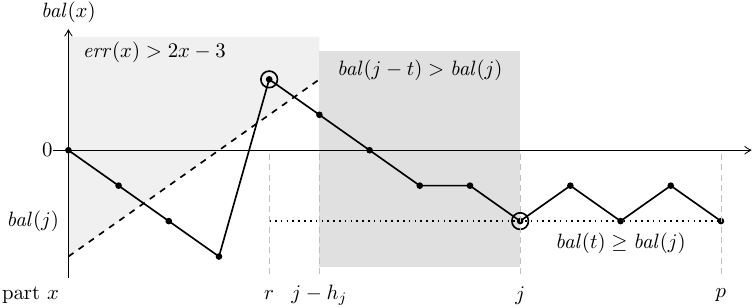}
  \caption{The balance of a distribution. The part $r$ is the largest $x$ with $\err(x) > 2x - 3$, that is, with $\bal(x)$ above the dashed line $\bal(x) = x - 3$. Among the parts $r, \dots, p$, part $j$ is the first part with the minimal balance (dotted line).}
  \label{fig:proof}
\end{figure}

We therefore choose $j$ as follows.
Let $r \in [1, p]$ be maximal such that $\err(r) > 2r - 3$; such an $r$ exists, since $\err(1) \ge 0 > 2 \cdot 1 - 3$.
Let $j \ge r$ be minimal such that $\bal(j) \le \bal(i)$ for all $i \in [r, p]$, that is, $j$ is the first part from part $r$ on at which the balance reaches its minimum over the parts $r, \dots, p$ (\cref{fig:proof}).
Since $\err(r) \ge 2r - 2$, we have $\bal(r) \ge r - 2$, and since $\bal(j) \le \bal(p) \le -1$, the balance falls by at least $r - 1$ from part $r$ to part $j$.
As it falls by at most one per part, $j - r \ge r - 1$, that is, $r \le \lceil j/2 \rceil = j - h_j$.
For every step $t \le h_j$ of $S_j$, the part $j - t$ therefore lies in $[r, j - 1]$ (shaded in \cref{fig:proof}).
Since $j$ is the smallest part in $[r, p]$ with the minimal balance, every part in $[r, j - 1]$ has a larger balance than $j$, so $\bal(j - t) > \bal(j)$.
For $x > j$, we have $\bal(x) \ge \bal(j)$, as $j$ is a part with the minimal balance in $[r, p]$, and $\bal(x) \le x - 3$, as $x > r$ and $r$ is maximal such that $\err(r) > 2r - 3$.
Before part $r$, $\bal$ may be smaller than $\bal(j)$.

\begin{theorem}\label{thm:lossless}
  For every $k \ge 1$, the balance scheme is lossless.
\end{theorem}
\begin{proof}
  Let $f$ be a distribution of at most $k$ errors, and let $r$ and $j$ be chosen as above.
  We show that $S_j$ accepts $f$, that is, that after every step $t$, the number of errors in the parts matched so far lies between $L[t]$ and $U[t]$.
  In the first phase, the lower bound is $0$, so it remains to show the two upper bounds of the first phase and the lower and the upper bound of the second phase.

  \begin{enumerate}
    \item \emph{Upper bound $t - 1$ after step $t \le h_j$.}
    As shown above, $\bal(j - t) > \bal(j)$, so by \cref{eq:fewer} with $x = j - t$ and $y = j$, the parts $j - t + 1, \dots, j$ contain at most $t - 1$ errors.

    \item \emph{Upper bound $j - 1$ after step $t \in [h_j + 1, j]$.}
    The parts $j - t + 1, \dots, j$ lie among the parts $1, \dots, j$, which contain $\err(j) = \bal(j) + j$ errors.
    Since $\bal(j) \le \bal(i)$ for all $i \in [r, p]$, we have $\bal(j) \le \bal(p) \le -1$, so $\err(j) \le j - 1$.

    \item \emph{Lower bound $t - j$ after step $t > j$.}
    Since $t > j \ge r$, the part $t$ lies in $[r, p]$, so $\bal(t) \ge \bal(j)$.
    By \cref{eq:block} with $x = j$ and $y = t$, the parts $j + 1, \dots, t$ contain $\bal(t) - \bal(j) + (t - j) \ge t - j$ errors, so the parts $1, \dots, t$ contain at least $t - j$ errors as well.

    \item \emph{Upper bound $\min(k, 2t - 3)$ after step $t > j$.}
    Since $t > j \ge r$ and $r$ is maximal, the parts $1, \dots, t$ contain $\err(t) \le 2t - 3$ errors, and they contain at most $k$ errors, since $f$ has at most $k$ errors.\qedhere
  \end{enumerate}
\end{proof}
We also checked \cref{thm:lossless} for every $k \le 12$ by enumerating all distributions of at most $k$ errors.

\section{The Bounds of the Balance Scheme Are Tight}
\label{sec:tightness}

The smaller the upper bounds and the larger the lower bounds of a search, the fewer strings are enumerated.
We now show that no single bound of the balance scheme can be changed in this direction: if we decrease one upper bound or increase one lower bound, there is a distribution of at most $k$ errors that no search accepts, so the scheme is no longer lossless.
This also holds if the changed bounds violate condition (b) of \cref{def:search}.

\begin{theorem}\label{thm:tightness}
  Let $k \ge 1$.
  If we increase one lower bound or decrease one upper bound of any search of the balance scheme, then the resulting scheme is not lossless.
\end{theorem}
\begin{proof}
  We write $L_i[s]$ and $U_i[s]$ for the lower and the upper bound of a search $S_i$ of the balance scheme after step $s$.
  Let $S_j$ be the search whose bound we change, let $t$ be the step after which this bound applies, and let $b$ be the value of this bound before the change, that is, $b = L_j[t]$ or $b = U_j[t]$.
  We construct a distribution $f$ of at most $k$ errors such that the parts that $S_j$ has matched after step $t$ contain exactly $b$ errors and every search $S_i$ with $i \ne j$ rejects $f$.
  Since $b$ is smaller than the increased lower bound or larger than the decreased upper bound, the changed search $S_j$ rejects $f$ as well, so no search of the resulting scheme accepts $f$, and the resulting scheme is not lossless.

  Let the \emph{base distribution} of $S_j$ assign no errors to part $j$ and one error to every other part; it has $p - 1 = k$ errors.
  We distinguish four cases: the upper bound $t - 1$, the lower bound $0$ or $t - j$, the upper bound $j - 1$ and the upper bound $\min(k, 2t - 3)$.
  For each case, $f$ is the base distribution, possibly with some errors moved to other parts or deleted, so $f$ has at most $k$ errors.
  \Cref{fig:tightness} depicts the four cases, and \cref{tab:tightness} shows $f$ for each case with $k = 10$, $j = 5$ and, in the last case, $t = 6$.
  Every search $S_i$ matches part $i$ in step $1$, and $U_i[1] = 0$, so a search $S_i$ with $f(i) > 0$ rejects $f$ in step $1$.
  Hence, for each case, it remains to show that

  \begin{enumerate}[\bfseries (i)]
    \item the parts that $S_j$ has matched after step $t$ contain exactly $b$ errors, and
    \item every search $S_i$ with $i \ne j$ and $f(i) = 0$ rejects $f$.
  \end{enumerate}
  \begin{figure}[t]
    \centering
    \includegraphics{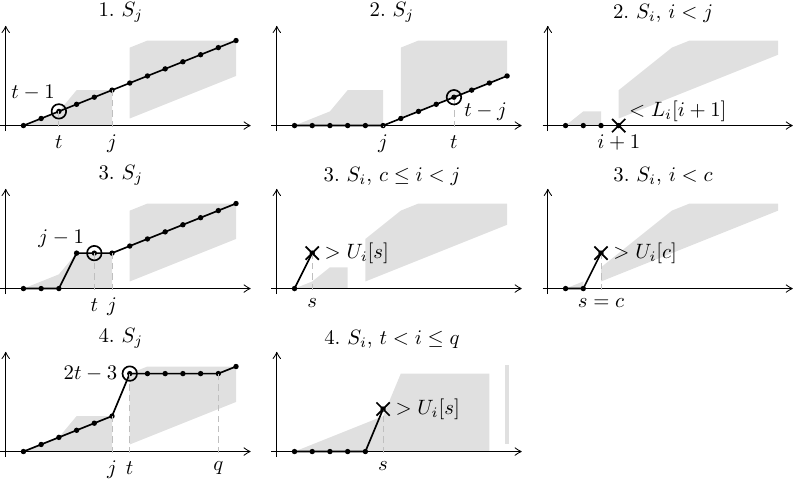}
    \caption{The four cases of the proof of \cref{thm:tightness}. Each panel shows one search over its steps. Gray: the numbers of errors that the search allows after each step. Black: the number of errors of $f$ in the parts that the search has matched after each step. Circle: step $t$ of $S_j$, after which these parts contain exactly $b$ errors. Cross: the step in which $S_i$ rejects $f$.}
    \label{fig:tightness}
  \end{figure}

  \begin{enumerate}
    \item \emph{Upper bound $b = U_j[t] = t - 1$, where $t \le h_j$.}
    Let $f$ be the base distribution.
    After step $t$, the matched parts $j - t + 1, \dots, j$ contain $t - 1 = b$ errors, one in each part except part $j$, which shows \textbf{(i)}.
    Every part $i \ne j$ contains one error, so there is no search $S_i$ with $i \ne j$ and $f(i) = 0$, which shows \textbf{(ii)}.

    \item \emph{Lower bound $b = L_j[t]$.}
    Let $f$ be the base distribution without the errors in the parts $1, \dots, j - 1$.
    If $t \le j$, the matched parts $j - t + 1, \dots, j$ contain no errors, and $L_j[t] = 0$ by \cref{def:balance-scheme}.
    If $t > j$, the matched parts $1, \dots, t$ contain the $t - j$ errors of the parts $j + 1, \dots, t$, and $L_j[t] = t - j$.
    This shows \textbf{(i)}.
    The parts $i \ne j$ with $f(i) = 0$ are the parts $1, \dots, j - 1$.
    After step $i + 1$, a search $S_i$ with $i < j$ has matched the parts $1, \dots, i + 1$, which must contain at least $L_i[i + 1] = 1$ error.
    Since $i + 1 \le j$, these parts contain no errors, so $S_i$ rejects $f$ in step $i + 1$, which shows \textbf{(ii)}.

    \item \emph{Upper bound $b = U_j[t] = j - 1$, where $h_j < t \le j$.}
    Let $c = j - h_j = \lceil j/2 \rceil$ be the part that $S_j$ matches in step $h_j + 1$, the first step with the upper bound $j - 1$.
    Let $f$ be the base distribution in which all $j - 1$ errors of the parts $1, \dots, j - 1$ are moved to part $c$.
    Since $t \ge h_j + 1$, the matched parts $j - t + 1, \dots, j$ include part $c$, and since all other parts among $1, \dots, j$ contain no errors, the matched parts contain exactly $j - 1 = b$ errors, which shows \textbf{(i)}.
    The parts $i \ne j$ with $f(i) = 0$ lie among the parts $1, \dots, j - 1$.
    Let $i < j$, and let $s$ be the step in which $S_i$ matches part $c$; after step $s$, the matched parts of $S_i$ contain at least the $j - 1$ errors of part $c$.
    If $i \ge c$, step $s$ lies in the first phase of $S_i$, in which $S_i$ matches the parts $i, i - 1, \dots, 1$ and allows at most $i - 1 < j - 1$ errors.
    If $i < c$, then $s = c$, since $S_i$ matches every part $x > i$ in step $x$ of its second phase.
    After step $c$, the upper bound of $S_i$ is $U_i[c] \le 2c - 3 < j - 1$, since $c \le (j + 1)/2$.
    In both cases, $S_i$ rejects $f$ in step $s$, which shows \textbf{(ii)}.

    \item \emph{Upper bound $b = U_j[t] = \min(k, 2t - 3)$, where $t > j$.}
    Let $q = \min(p, 2t - 2)$; we have $q \ge t$, since $t \le p$ and $t > j \ge 1$.
    Let $f$ be the base distribution in which the errors of the parts $t + 1, \dots, q$ are moved to part $t$, so part $t$ contains $q - t + 1$ errors.
    After step $t$, the matched parts $1, \dots, t$ contain the errors that the parts $1, \dots, q$ contain in the base distribution.
    In the base distribution, part $j < t$ is the only one of the parts $1, \dots, q$ without an error, so these parts contain $q - 1 = \min(p - 1, 2t - 3) = \min(k, 2t - 3) = b$ errors, which shows \textbf{(i)}.
    The parts $i \ne j$ with $f(i) = 0$ are the parts $t + 1, \dots, q$.
    A search $S_i$ with $i \in [t + 1, q]$ matches the parts $i, i - 1, \dots, t$ in its first $s = i - t + 1$ steps.
    These parts contain the $q - t + 1$ errors of part $t$, and $q - t + 1 \ge s$, since $i \le q$.
    By
    \[
      s \le h_i \Leftrightarrow i - t + 1 \le \lfloor i/2 \rfloor \Leftrightarrow \lceil i/2 \rceil \le t - 1 \Leftrightarrow i \le 2t - 2
    \]
    and $i \le q \le 2t - 2$, we have $s \le h_i$, so $U_i[s] = s - 1 < s$, and $S_i$ rejects $f$ in step $s$, which shows \textbf{(ii)}.\qedhere
  \end{enumerate}
\end{proof}
\begin{table}[h]
  \centering
  \caption{The distribution $f$ of the proof of \cref{thm:tightness} in each of its four cases, for $k = 10$ errors and the search $S_5$.}
  \label{tab:tightness}
  \begin{tabular}{@{}l*{11}{c}@{}}
    \toprule
    & \multicolumn{11}{c}{part} \\
    \cmidrule(l){2-12}
    changed bound & 1 & 2 & 3 & 4 & 5 & 6 & 7 & 8 & 9 & 10 & 11 \\
    \midrule
    $U_5[t] = t - 1$ for $t \le 2$ (base distribution) & 1 & 1 & 1 & 1 & 0 & 1 & 1 & 1 & 1 & 1 & 1 \\
    $L_5[t]$ for every $t$ & 0 & 0 & 0 & 0 & 0 & 1 & 1 & 1 & 1 & 1 & 1 \\
    $U_5[t] = 4$ for $3 \le t \le 5$ & 0 & 0 & 4 & 0 & 0 & 1 & 1 & 1 & 1 & 1 & 1 \\
    $U_5[6] = 9$ & 1 & 1 & 1 & 1 & 0 & 5 & 0 & 0 & 0 & 0 & 1 \\
    \bottomrule
  \end{tabular}
\end{table}
The greedy heuristic of Renders et al.~\cite{RDRF24} goes through the bounds of a lossless scheme one by one and decreases each upper bound and increases each lower bound as far as the bounds stay non-decreasing and the scheme stays lossless.
By \cref{thm:tightness}, it changes no bound of the balance scheme.
We also checked \cref{thm:tightness} by computer: for every $k \le 12$, we enumerated all distributions of at most $k$ errors, and for every $k \le 100$ and every changed bound, we checked that no search of the resulting scheme accepts the distribution $f$ of the proof.

\section{Experiments}
\label{sec:experiments}

We compare the balance scheme with the minU schemes~\cite{RDRF24j} for $k \le 7$ and the greedy schemes~\cite{RDRF24} for $8 \le k \le 13$, which are the most optimized known schemes for these $k$, and with five arbitrary-$k$ schemes that are proven to be lossless: the pigeonhole scheme~\cite{LLTWWY09}, the suffix filter~\cite{KN07}, the 01 scheme~\cite{Poc19} and the two schemes of Kucherov et al.~\cite{KST16} that minimize the critical string, with $k + 1$ and with $k + 2$ parts.
We measure the scheme with $k + 1$ parts only for even $k$, because it has $\Theta(k^2)$ searches for odd $k$, and the scheme with $k + 2$ parts only for $k \le 64$, because it has $\Theta(k^2)$ searches for every $k$.
We also compare with the GR schemes~\cite{GR25}.
To check that the GR schemes are lossless, we let the constraint solver CP-SAT~\cite{CPSAT} search for a distribution of at most $k$ errors that every search rejects.
For every $k \le 128$ that we measure, the solver proved that no such distribution exists; for larger $k$, the solver exceeded 10 minutes or the available memory.
For $k \le 4$, we also compare with the greedily computed schemes of Kucherov et al.~\cite{KST16} with $k + 1$ and with $k + 2$ parts and with the schemes of Kianfar et al.~\cite{KPTLR17}, and for $k = 4$ with ManBest~\cite{Poc19}.
For $k = 1$, Kucherov et al.\ give no scheme, so we use the schemes of \texttt{Columba}~\cite{RDGF25} with the same numbers of parts.
\Cref{fig:relative} shows, for the Hamming and the edit distance, the throughput of the minU schemes, the greedy schemes, the suffix filter and the GR schemes divided by the throughput of the balance scheme; of the five arbitrary-$k$ schemes that are proven to be lossless, \cref{fig:relative} shows only the suffix filter, because the suffix filter is the fastest of the five in most measurements.
\Cref{fig:rate} shows the same measurements against the error rate $k / m$, where $m$ is the length of the pattern.
\Cref{tab:others} shows the throughput of all schemes relative to the balance scheme, averaged over all pattern lengths and $k$.
Kianfar et al.~\cite{KPTLR17} rate schemes by the number of nodes of their search trees; we compare the schemes by their running time instead, because the number of nodes does not always predict the running time well~\cite{GR25}.

\subsection{Setup}
We evaluate the balance scheme with the bidirectional r-index \texttt{Move-rb}~\cite{FN27} (\url{https://github.com/LukasNalbach/Move-r}); the scheme files, scripts and results are available at \url{https://doi.org/10.5281/zenodo.25561016}.
A locate query executes the same searches as a count query and then computes the positions of the occurrences.
The time to compute the positions depends on the number of occurrences, and this number is usually almost the same for every search scheme.
Therefore, we measure count queries.
For the Hamming distance, all lossless schemes find the same occurrences.
For the edit distance, an occurrence often overlaps other occurrences that start or end a few positions earlier or later.
\texttt{Move-rb} does not count all of these occurrences, and the counted occurrences depend on the search scheme.
Therefore, the number of counted occurrences differs between the schemes.
The number for another scheme differs from the number for the balance scheme by 0.4\,\% in the median and by at most 29\,\%.
\texttt{Move-rb} merges the suffix array intervals that the searches find, so an occurrence that several searches find is counted once.
For every scheme, we split the pattern into parts whose lengths differ by at most one.

We use three texts, in which each symbol is one byte: chr19 (55.8~GB), which Boucher et al.~\cite{BGKLMM19} also used, consists of 1,000 haplotypes of chromosome~19 from the 1000 Genomes Project~\cite{G1000-15}; sars2 (84.6~GB) consists of 2.9 million SARS-CoV-2 genomes from NCBI Virus~\cite{HatcherEtAl17}; dewiki (85.9~GB) is a partly synthetic text over an alphabet of 211 byte values.
We generated dewiki from the first 21.5~GB of an XML dump of the German Wikipedia from August 2026~\cite{WikiDumps}, which contains all revisions of each article: we inserted three copies of each revision after the revision, and we applied random edits to the copies, about one edit per 28~kB.
The patterns are substrings of the text at random positions; in chr19 and sars2, they contain only the symbols A, C, G and T.
For each text and distance, we use the pattern lengths $m = 10 \cdot 2^i$ for $i \in [0, 10]$ and the numbers of errors $k$ = 1, 2, 3, 4, 5, 7, 9, 11, 13, 15, 17, 20, 24, 28, 32, 38, 42, 48, 56, 64, 80, 96, 112, 128, 160, 192, 224, 256, 320, 384 and 448 with $k \le m/4$.
For each text, distance and pattern length, we stop increasing $k$ once the balance scheme needs more than 2 seconds of CPU time per pattern; for $k \le 13$, we use the minU or greedy scheme instead of the balance scheme for this criterion.
If a scheme needs more than 60 seconds of CPU time per pattern, or more than 20 minutes for the patterns of a measurement, we do not measure the scheme for this and larger $k$ with the same text, distance and pattern length.

All queries are executed on nodes of the LiDO3 cluster with two AMD EPYC 7542 processors with 32 cores each and 1~TiB of RAM.
Each node executes two series of measurements at the same time, each with 32 threads that are bound to the cores and the memory of one processor.
For each text, distance, pattern length and $k$, we measure all schemes with the same patterns: at least 256 patterns, and so many that the slowest scheme needs at least 10 seconds.
We add the query times of the 32 threads and call the sum the CPU time, and we compute the throughput as the number of patterns divided by one 32nd of the CPU time.

\begin{figure}[p]
  \centering
  \begin{tikzpicture}
  \begin{groupplot}[group style={group size=3 by 2, horizontal sep=0pt, vertical sep=27pt, yticklabels at=edge left},
      scale only axis, width=0.29\linewidth, height=0.225\linewidth, xmode=log, ymode=log, log basis x=10,
      ymin=0.035705, ymax=1.6669, ytick={0.05,0.1,0.2,0.3,0.5,1}, yticklabels={{0.05},{0.1},{0.2},{0.3},{0.5},{1}}, minor ytick={0.04,0.06,0.07,0.08,0.09,0.4,0.6,0.7,0.8,0.9}, x tick label style={font=\scriptsize}, ylabel style={align=center}]
    \nextgroupplot[title={chr19}, xmin=0.8, xmax=560, xtick={1,3,10,30,100,300}, xticklabels={{1},{3},{10},{30},{100},{300}}, minor xtick={2,4,5,6,7,8,9,20,40,50,60,70,80,90,200,400,500}, ylabel={relative throughput\\(hamming)}, legend to name=leg-relative, legend columns=5, legend cell align=left, legend style={font=\small, /tikz/every even column/.append style={column sep=10pt}}]
    \addlegendimage{black!45, dashed, thick}
    \addlegendentry{balance}
    \addlegendimage{minuscheme}
    \addlegendentry{minU}
    \addlegendimage{greedyscheme}
    \addlegendentry{greedy}
    \addlegendimage{suffixfilter}
    \addlegendentry{suffix filter}
    \addlegendimage{gottliebreinert}
    \addlegendentry{GR}
    \draw[black!45, dashed, thick] (axis cs:0.5,1) -- (axis cs:2000,1);
    \addplot[minuscheme, forget plot] coordinates {(1,0.998332) (2,0.97579) (3,1.06752) (4,1.11901) (5,1.12759) (7,1.34136)};
    \addplot[greedyscheme, forget plot] coordinates {(9,1.01371) (11,0.992104) (13,0.997565)};
    \addplot[suffixfilter, forget plot] coordinates {(1,0.997655) (2,0.946387) (3,0.828846) (4,0.767232) (5,0.746071) (7,0.592028) (9,0.52539) (11,0.579705) (13,0.540438) (15,0.487124) (17,0.485663) (20,0.446007) (24,0.493427) (28,0.479977) (32,0.428689) (38,0.445031) (42,0.449949) (48,0.441123) (56,0.407496) (64,0.381982) (80,0.351775) (96,0.404432) (112,0.382676) (128,0.320978) (160,0.284407) (192,0.343307) (224,0.306086) (256,0.252233) (320,0.30944) (384,0.223777) (448,0.161484)};
    \addplot[gottliebreinert, forget plot] coordinates {(1,1.00294) (2,1.00326) (3,0.925445) (4,0.886579) (5,0.821043) (7,0.638736) (9,0.526042) (11,0.594025) (13,0.515505) (15,0.444748) (17,0.398142) (20,0.329943) (24,0.409809) (28,0.348699) (32,0.297453) (38,0.419614) (42,0.36851) (48,0.310366) (56,0.245641) (64,0.366132) (80,0.27228) (96,0.200902) (112,0.325443) (128,0.160787) (160,0.0939494) (192,0.18575) (224,0.113711) (256,0.0726859) (320,0.132676)};
    \nextgroupplot[title={sars2}, xmin=0.8, xmax=140.71, xtick={1,2,5,10,20,50,100}, xticklabels={{1},{2},{5},{10},{20},{50},{100}}, minor xtick={3,4,6,7,8,9,30,40,60,70,80,90}]
    \draw[black!45, dashed, thick] (axis cs:0.5,1) -- (axis cs:2000,1);
    \addplot[minuscheme, forget plot] coordinates {(1,0.999688) (2,0.984526) (3,1.09909) (4,1.16967) (5,1.19048) (7,1.4158)};
    \addplot[greedyscheme, forget plot] coordinates {(9,1.00166) (11,0.976805) (13,0.970311)};
    \addplot[suffixfilter, forget plot] coordinates {(1,1.00024) (2,0.946917) (3,0.823229) (4,0.773134) (5,0.748778) (7,0.581258) (9,0.477323) (11,0.534416) (13,0.491193) (15,0.443346) (17,0.419312) (20,0.366907) (24,0.417194) (28,0.395937) (32,0.36535) (38,0.352982) (42,0.360954) (48,0.350942) (56,0.339095) (64,0.32239) (80,0.267854)};
    \addplot[gottliebreinert, forget plot] coordinates {(1,1.00162) (2,1.01085) (3,0.957111) (4,0.966132) (5,0.904155) (7,0.775736) (9,0.610305) (11,0.977298) (13,0.8004) (15,0.650242) (17,0.562898) (20,0.444314) (24,0.97922) (28,0.73238) (32,0.35863) (38,0.223668) (42,1.00293) (48,0.749625) (56,0.376712) (64,0.172997) (80,0.0410607)};
    \nextgroupplot[title={dewiki}, xmin=0.8, xmax=480, xtick={1,3,10,30,100,300}, xticklabels={{1},{3},{10},{30},{100},{300}}, minor xtick={2,4,5,6,7,8,9,20,40,50,60,70,80,90,200,400}]
    \draw[black!45, dashed, thick] (axis cs:0.5,1) -- (axis cs:2000,1);
    \addplot[minuscheme, forget plot] coordinates {(1,0.999029) (2,0.940893) (3,1.07531) (4,1.11828) (5,1.17072) (7,1.44948)};
    \addplot[greedyscheme, forget plot] coordinates {(9,1.00588) (11,0.988416) (13,0.991822)};
    \addplot[suffixfilter, forget plot] coordinates {(1,0.998836) (2,0.950695) (3,0.824404) (4,0.722198) (5,0.675445) (7,0.534492) (9,0.487971) (11,0.481813) (13,0.436237) (15,0.379506) (17,0.525682) (20,0.479723) (24,0.58045) (28,0.567036) (32,0.529066) (38,0.529349) (42,0.485856) (48,0.491646) (56,0.53108) (64,0.528474) (80,0.535166) (96,0.527549) (112,0.520873) (128,0.483121) (160,0.464187) (192,0.411609) (224,0.408417) (256,0.351152) (320,0.305625) (384,0.384327)};
    \addplot[gottliebreinert, forget plot] coordinates {(1,1.00346) (2,1.00706) (3,0.8878) (4,0.816514) (5,0.700238) (7,0.628458) (9,0.521758) (11,0.526071) (13,0.425097) (15,0.360106) (17,0.356581) (20,0.301068) (24,0.349767) (28,0.28607) (32,0.265493) (38,0.241665) (42,0.306037) (48,0.287984) (56,0.253194) (64,0.277101) (80,0.226126) (96,0.287646) (112,0.22732) (128,0.170695) (160,0.213147) (192,0.177183) (224,0.136993) (256,0.111183)};
    \nextgroupplot[title={chr19}, xmin=0.8, xmax=138.915, xtick={1,2,5,10,20,50,100}, xticklabels={{1},{2},{5},{10},{20},{50},{100}}, minor xtick={3,4,6,7,8,9,30,40,60,70,80,90}, ylabel={relative throughput\\(edit)}, xlabel={$k$}]
    \draw[black!45, dashed, thick] (axis cs:0.5,1) -- (axis cs:2000,1);
    \addplot[minuscheme, forget plot] coordinates {(1,0.997653) (2,0.957778) (3,1.06381) (4,1.08892) (5,1.12675) (7,1.30143)};
    \addplot[greedyscheme, forget plot] coordinates {(9,1.03035) (11,1.00125) (13,1.01065)};
    \addplot[suffixfilter, forget plot] coordinates {(1,0.998155) (2,0.958167) (3,0.80142) (4,0.723412) (5,0.710476) (7,0.521987) (9,0.462172) (11,0.488216) (13,0.45747) (15,0.426595) (17,0.440908) (20,0.407636) (24,0.386661) (28,0.345472) (32,0.319714) (38,0.281568) (42,0.278005) (48,0.229408) (56,0.197803) (64,0.315963) (80,0.266028) (96,0.188449)};
    \addplot[gottliebreinert, forget plot] coordinates {(1,1.00475) (2,1.00761) (3,0.876621) (4,0.812293) (5,0.72204) (7,0.541802) (9,0.474952) (11,0.531691) (13,0.456067) (15,0.531629) (17,0.480518) (20,0.413703) (24,0.458793) (28,0.387939) (32,0.34429) (38,0.423563) (42,0.357138) (48,0.19757) (56,0.427693) (64,0.309908) (80,0.467676)};
    \nextgroupplot[title={sars2}, xmin=0.8, xmax=23.4281, xtick={1,2,5,10,20}, xticklabels={{1},{2},{5},{10},{20}}, minor xtick={3,4,6,7,8,9}, xlabel={$k$}]
    \draw[black!45, dashed, thick] (axis cs:0.5,1) -- (axis cs:2000,1);
    \addplot[minuscheme, forget plot] coordinates {(1,1.0038) (2,0.969797) (3,1.05286) (4,1.02042) (5,1.04554) (7,0.97104)};
    \addplot[greedyscheme, forget plot] coordinates {(9,1.11045) (11,1.05618) (13,1.11184)};
    \addplot[suffixfilter, forget plot] coordinates {(1,1.0047) (2,0.968139) (3,0.885265) (4,0.818125) (5,0.865698) (7,0.63804) (9,0.503739) (11,0.635888) (13,0.630219) (15,0.579437) (17,0.685217)};
    \addplot[gottliebreinert, forget plot] coordinates {(1,1.0046) (2,1.02013) (3,1.0196) (4,1.02944) (5,0.990687) (7,0.875647) (9,0.772522) (11,1.43622) (13,1.27363) (15,1.05061) (17,0.847278)};
    \nextgroupplot[title={dewiki}, xmin=0.8, xmax=140.71, xtick={1,2,5,10,20,50,100}, xticklabels={{1},{2},{5},{10},{20},{50},{100}}, minor xtick={3,4,6,7,8,9,30,40,60,70,80,90}, xlabel={$k$}]
    \draw[black!45, dashed, thick] (axis cs:0.5,1) -- (axis cs:2000,1);
    \addplot[minuscheme, forget plot] coordinates {(1,0.998065) (2,0.957139) (3,1.06356) (4,1.08965) (5,1.17493) (7,1.36754)};
    \addplot[greedyscheme, forget plot] coordinates {(9,0.891677) (11,1.12359) (13,1.28565)};
    \addplot[suffixfilter, forget plot] coordinates {(1,0.999075) (2,0.960508) (3,0.803452) (4,0.679415) (5,0.645052) (7,0.540102) (9,0.464903) (11,0.410658) (13,0.497314) (15,0.479482) (17,0.433851) (20,0.501856) (24,0.460798) (28,0.386063) (32,0.377295) (38,0.432073) (42,0.41832) (48,0.408342) (56,0.37852) (64,0.371462) (80,0.319386)};
    \addplot[gottliebreinert, forget plot] coordinates {(1,1.00312) (2,1.0139) (3,0.880776) (4,0.816198) (5,0.825748) (7,0.670706) (9,0.512665) (11,0.485623) (13,0.57982) (15,0.428516) (17,0.425678) (20,0.479803) (24,0.415426) (28,0.532217) (32,0.450142) (38,0.454381) (42,0.648019) (48,0.645563) (56,0.463986) (64,0.511894)};
  \end{groupplot}
\end{tikzpicture}

\smallskip
\ref*{leg-relative}
  \caption{The throughput of other schemes divided by the throughput of the balance scheme, for count queries with the Hamming and the edit distance, against the number $k$ of errors. Each value is the geometric mean over the pattern lengths at which both schemes stayed within the time limits at this $k$; \cref{sec:per-m} shows each pattern length. A line ends at the largest $k$ at which the scheme's running time stayed within the time limit.}
  \label{fig:relative}

  \bigskip
  \input{charts/relative-rate}
  \caption{The relative throughput as in \cref{fig:relative} against the error rate $k / m$. Each value is the geometric mean over the combinations of pattern length and $k$ whose error rate lies in a range $[2^b, 2^{b + 1})$ for an integer $b$; the last range contains only the error rate $1/4$.}
  \label{fig:rate}
\end{figure}

\begin{table}[t]
  \centering
  \caption{The throughput of the other schemes divided by the throughput of the balance scheme for the same patterns, as the geometric mean over all pattern lengths and numbers $k$ of errors. The column $k$ shows the numbers of errors for which a scheme is defined; for the schemes of Kucherov et al.\ that minimize the critical string, it shows the numbers of errors for which we measured the schemes.}
  \label{tab:others}
  \setlength{\tabcolsep}{4pt}
  \begin{tabular}{@{}llrrrrrr@{}}
  \toprule
  & & \multicolumn{3}{c}{Hamming} & \multicolumn{3}{c}{Edit} \\
  \cmidrule(lr){3-5} \cmidrule(l){6-8}
  scheme & $k$ & chr19 & sars2 & dewiki & chr19 & sars2 & dewiki \\
  \midrule
  minU & $\le 7$ & 1.09 & 1.11 & 1.10 & 1.08 & 1.01 & 1.09 \\
  greedy & $8$ to $13$ & 1.00 & 0.98 & 1.00 & 1.01 & 1.09 & 1.08 \\
  pigeonhole & all & 0.26 & 0.42 & 0.24 & 0.32 & 0.50 & 0.30 \\
  01 & all & 0.36 & 0.54 & 0.33 & 0.39 & 0.56 & 0.37 \\
  suffix filter & all & 0.52 & 0.62 & 0.56 & 0.49 & 0.80 & 0.55 \\
  Gottlieb \& Reinert & all & 0.46 & 0.76 & 0.43 & 0.56 & 1.01 & 0.63 \\
  Kucherov et al., critical string, $k + 1$ & even & 0.35 & 0.57 & 0.34 & 0.39 & 0.90 & 0.44 \\
  Kucherov et al., critical string, $k + 2$ & $\le 64$ & 0.11 & 0.18 & 0.12 & 0.13 & 0.31 & 0.15 \\
  Kianfar et al. & $\le 4$ & 0.76 & 0.95 & 0.49 & 0.54 & 0.86 & 0.40 \\
  Kucherov et al., $k + 1$ & $\le 4$ & 0.91 & 0.90 & 0.88 & 0.91 & 0.91 & 0.88 \\
  Kucherov et al., $k + 2$ & $\le 4$ & 0.79 & 0.81 & 0.74 & 0.78 & 0.84 & 0.72 \\
  ManBest & $4$ & 0.90 & 0.98 & 0.86 & 0.82 & 0.95 & 0.83 \\
  \bottomrule
\end{tabular}

\end{table}

\begin{table}[b]
  \centering
  \caption{The throughput of the balance scheme in patterns per second with 32 threads for the pattern lengths $m = 320$ and $m = 1{,}280$; -- = not within the time limits.}
  \label{tab:throughput}
  \begin{tabular}{@{}lllrrrrrrr@{}}
  \toprule
  & & & \multicolumn{7}{c}{$k$} \\
  \cmidrule(l){4-10}
  text & distance & $m$ & $1$ & $5$ & $13$ & $24$ & $48$ & $96$ & $192$ \\
  \midrule
  chr19 & Hamming & 320 & 180,000 & 65,400 & 26,700 & 4,790 & 122 & -- & -- \\
  chr19 & Hamming & 1,280 & 41,500 & 9,180 & 3,940 & 2,310 & 1,220 & 492 & 43.7 \\
  chr19 & Edit & 320 & 151,000 & 50,000 & 9,810 & 562 & -- & -- & -- \\
  chr19 & Edit & 1,280 & 32,600 & 7,690 & 2,350 & 761 & 129 & 10.3 & -- \\
  sars2 & Hamming & 320 & 5,570 & 395 & 161 & 93.8 & 48.5 & -- & -- \\
  sars2 & Hamming & 1,280 & 639 & 17.0 & -- & -- & -- & -- & -- \\
  sars2 & Edit & 320 & 3,660 & 173 & 17.9 & -- & -- & -- & -- \\
  sars2 & Edit & 1,280 & 434 & 9.93 & -- & -- & -- & -- & -- \\
  dewiki & Hamming & 320 & 112,000 & 28,500 & 9,220 & 1,490 & 114 & -- & -- \\
  dewiki & Hamming & 1,280 & 28,500 & 5,600 & 2,310 & 1,380 & 770 & 333 & 82.9 \\
  dewiki & Edit & 320 & 82,900 & 17,100 & 1,870 & 203 & -- & -- & -- \\
  dewiki & Edit & 1,280 & 19,500 & 3,530 & 898 & 302 & 42.1 & -- & -- \\
  \bottomrule
\end{tabular}

\end{table}

\subsection{Results}
For $k > 13$, the balance scheme is faster than each of the five arbitrary-$k$ schemes that are proven to be lossless, except for $m = 160$ on dewiki.
On average over all pattern lengths and all $k > 13$, the balance scheme is, depending on the text, 2.0 to 2.6 times faster than the fastest of these five schemes for the Hamming distance and 1.6 to 2.9 times faster for the edit distance, and it is up to 7.5 times faster for the Hamming distance and up to 23.7 times faster for the edit distance.
The suffix filter is the fastest of the five schemes in 335 of the 391 combinations of text, distance, pattern length and $k > 13$, and the scheme of Kucherov et al.\ with $k + 1$ parts that minimizes the critical string is the fastest in 55 of the 294 combinations for which we measured it.
For $k > 13$, the balance scheme is on average 2.1 to 3.7 times faster than the GR schemes for the Hamming distance, and 2.1 to 2.5 times faster for the edit distance on chr19 and dewiki; on sars2, where we measured the edit distance only up to $k = 17$, the two kinds of schemes are about equally fast.
We also compare the balance scheme with the two schemes of Kucherov et al.\ that minimize the critical string.
For $k > 13$, the balance scheme is on average 2.8 to 3.6 times faster than the scheme with $k + 1$ parts and 18 to 31 times faster than the scheme with $k + 2$ parts, depending on the text and the distance.
We did not measure the scheme with $k + 1$ parts for the edit distance on sars2.
We measure the greedy schemes for $k = 9$, $11$ and $13$.
For the Hamming distance, the balance scheme is as fast as the greedy schemes: on each text, the average throughputs of the two schemes differ by at most 2\,\%.
For the edit distance, the greedy schemes are on average 1 to 9\,\% faster than the balance scheme, depending on the text.
For $k = 1$ and $k = 2$, the minU schemes and the balance scheme are about equally fast.
\Cref{tab:throughput} shows the throughput of the balance scheme in patterns per second.
In \cref{tab:throughput}, the throughput falls with $k$.
For small $k$, the throughput is higher for $m = 320$ than for $m = 1{,}280$, because the searches match fewer symbols for $m = 320$.
For large $k$, the throughput is lower for $m = 320$ than for $m = 1{,}280$, because the parts are shorter for $m = 320$ and the searches therefore enumerate more strings.
For $m = 1{,}280$, the throughput on sars2, whose patterns occur much more often than the patterns of the other texts, is at least 44 times lower than on chr19 and dewiki.
For $3 \le k \le 7$, the minU schemes are on average faster than the balance scheme, except for the edit distance on sars2.
For the Hamming distance, the minU schemes are on average 7 to 10\,\% faster for $k = 3$ and 34 to 45\,\% faster for $k = 7$.
For the edit distance and $k = 7$, the minU schemes are on average 30\,\% faster on chr19 and 37\,\% faster on dewiki.
For the edit distance on sars2, the average throughputs of the minU schemes and the balance scheme differ by at most 6\,\% for every $k \le 7$.

On chr19, the speedup of the balance scheme over the suffix filter grows with $k$ for both distances.
On sars2, this speedup grows with $k$ for the Hamming distance.
On dewiki, the balance scheme is on average 1.7 to 3.3 times faster than the suffix filter for each $k > 10$ (\cref{fig:relative}).
One reason for the speedups over the suffix filter is that the balance scheme has smaller upper bounds in the second phase.
The search $S_j$ of the suffix filter first matches the parts $j, \dots, k + 1$ and then allows up to $k$ errors.
The search $S_j$ of the balance scheme first matches the parts $j, \dots, 1$ and then allows at most $2t - 3$ errors in the parts $1, \dots, t$ after each step $t$.
For $m = 160$ on dewiki, the suffix filter is faster than the balance scheme for some $k > 13$, because a few patterns take most of the running time of the balance scheme.
For $k = 20$ and the Hamming distance, the suffix filter is 3.5 times faster than the balance scheme, and two of the 256 patterns take 78\,\% of the running time of the balance scheme.
The relative throughput of the GR schemes depends on the error rate $k / m$ (\cref{fig:rate}).
Up to $k / m = 1\,\%$, they are about as fast as the balance scheme on every text.
On chr19 and dewiki, the balance scheme is on average 1.7 to 3.8 times faster for error rates above 2\,\% and up to 5\,\%, and 3.8 to 10.9 times faster for error rates above 5\,\%.
On sars2, however, the GR schemes are faster than the balance scheme for error rates above 1\,\% and below 12.5\,\%, on average by 10\,\% for the Hamming distance and by 35\,\% for the edit distance; for error rates of at least 12.5\,\%, the balance scheme is on average 3.9 times faster for the Hamming distance and 2.7 times faster for the edit distance.
On average, the pigeonhole scheme and the 01 scheme reach 24 to 56\,\% of the throughput of the balance scheme for both distances (\cref{tab:others}).
The schemes for $k \le 4$ in \cref{tab:others} reach 40 to 98\,\% of the throughput of the balance scheme, and the fastest of these schemes, ManBest and the scheme of Kucherov et al.\ with $k + 1$ parts, reach at least 82\,\%.
For $k = 2$ and $k = 4$, the scheme of Kucherov et al.\ with $k + 1$ parts that minimizes the critical string reaches on average 83 to 90\,\% of the throughput of the balance scheme.

\section{Conclusion}
\label{sec:conclusion}

The balance scheme is a search scheme with $k + 1$ parts and $k + 1$ searches for every $k$.
We proved that the balance scheme is lossless and that its bounds are tight: if we decrease one upper bound or increase one lower bound, the scheme is no longer lossless.
In our experiments with $k > 13$, the balance scheme is on average faster than the five other arbitrary-$k$ schemes that are proven to be lossless.
The balance scheme is about as fast as the greedy schemes for $8 \le k \le 13$ and on average slower than the minU schemes for $3 \le k \le 7$.
It is about as fast as the GR schemes up to an error rate $k / m$ of 1\,\% and faster for higher error rates on chr19 and dewiki, whereas on sars2, the GR schemes are faster for error rates above 1\,\% and below 12.5\,\%.
Although the bounds of the balance scheme are tight, other schemes can be faster.
For example, the minU schemes are on average faster for $3 \le k \le 7$.
The minU schemes match the parts in other orders and have other bounds.
Two questions remain open.
How much faster than the balance scheme can a scheme with $k + 1$ parts be for large $k$?
Can a scheme with more than $k + 1$ parts, such as the GR schemes with $k + 2$ parts, also be faster than the balance scheme for higher error rates?

\section*{Acknowledgements}
The author gratefully acknowledges the computing time provided on the Linux HPC cluster at Technical University Dortmund (LiDO3), partially funded in the course of the Large-Scale Equipment Initiative by the Deutsche Forschungsgemeinschaft (DFG, German Research Foundation) as project 271512359.

\appendix
\raggedbottom
\section{Measurements for Each Pattern Length}
\label{sec:per-m}

\Cref{fig:per-m-chr19,fig:per-m-sars2,fig:per-m-dewiki} show the throughput relative to the balance scheme as in \cref{fig:relative} for each pattern length and the Hamming distance.
\Cref{fig:per-m-edit-chr19,fig:per-m-edit-sars2,fig:per-m-edit-dewiki} show it for each pattern length and the edit distance.

\begin{figure}[H]
  \centering
  \input{charts/relative-chr19}
  \caption{The relative throughput as in \cref{fig:relative}, for the Hamming distance, chr19 and each pattern length $m$.}
  \label{fig:per-m-chr19}
\end{figure}

\begin{figure}[H]
  \centering
  \begin{tikzpicture}
  \begin{groupplot}[group style={group size=4 by 3, horizontal sep=0pt, vertical sep=25pt, yticklabels at=edge left},
      scale only axis, width=0.2199\linewidth, height=0.155\linewidth, xmode=log, ymode=log, log basis x=10,
      ymin=0.0218284, ymax=1.66957, ytick={0.05,0.1,0.2,0.5,1}, yticklabels={{0.05},{0.1},{0.2},{0.5},{1}}, minor ytick={0.03,0.04,0.06,0.07,0.08,0.09,0.3,0.4,0.6,0.7,0.8,0.9}, x tick label style={font=\scriptsize}]
    \nextgroupplot[title={$m = 10$}, xmin=0.8, xmax=2.5, xtick={1,2}, xticklabels={{1},{2}}, minor xtick={}]
    \draw[black!45, dashed, thick] (axis cs:0.5,1) -- (axis cs:2000,1);
    \addplot[minuscheme, forget plot] coordinates {(1,0.996459) (2,0.984154)};
    \addplot[suffixfilter, forget plot] coordinates {(1,0.994798) (2,0.983126)};
    \addplot[gottliebreinert, forget plot] coordinates {(1,0.997316) (2,1.02828)};
    \nextgroupplot[title={$m = 20$}, xmin=0.8, xmax=6.25, xtick={1,2,5}, xticklabels={{1},{2},{5}}, minor xtick={3,4,6}]
    \draw[black!45, dashed, thick] (axis cs:0.5,1) -- (axis cs:2000,1);
    \addplot[minuscheme, forget plot] coordinates {(1,1.00214) (2,0.905855) (3,1.23582) (4,1.25069) (5,1.11512)};
    \addplot[suffixfilter, forget plot] coordinates {(1,1.00194) (2,0.958862) (3,0.625675) (4,0.584352) (5,0.930128)};
    \addplot[gottliebreinert, forget plot] coordinates {(1,0.999508) (2,1.00096) (3,0.87499) (4,0.822065) (5,0.771768)};
    \nextgroupplot[title={$m = 40$}, xmin=0.8, xmax=11.8125, xtick={1,2,5,10}, xticklabels={{1},{2},{5},{10}}, minor xtick={3,4,6,7,8,9}]
    \draw[black!45, dashed, thick] (axis cs:0.5,1) -- (axis cs:2000,1);
    \addplot[minuscheme, forget plot] coordinates {(1,1.00077) (2,1.00023) (3,1.06069) (4,1.12318) (5,1.20546) (7,1.37151)};
    \addplot[greedyscheme, forget plot] coordinates {(9,1.01117)};
    \addplot[suffixfilter, forget plot] coordinates {(1,0.999952) (2,0.93677) (3,0.862194) (4,0.787598) (5,0.679684) (7,0.335783) (9,0.221179)};
    \addplot[gottliebreinert, forget plot] coordinates {(1,0.998666) (2,1.00204) (3,0.955287) (4,0.821867) (5,0.521086) (7,0.13697) (9,0.0604315)};
    \nextgroupplot[title={$m = 80$}, xmin=0.8, xmax=25, xtick={1,2,5,10,20}, xticklabels={{1},{2},{5},{10},{20}}, minor xtick={3,4,6,7,8,9}]
    \draw[black!45, dashed, thick] (axis cs:0.5,1) -- (axis cs:2000,1);
    \addplot[minuscheme, forget plot] coordinates {(1,0.999381) (2,0.996526) (3,1.07008) (4,1.14472) (5,1.2102) (7,1.44162)};
    \addplot[greedyscheme, forget plot] coordinates {(9,1.00707) (11,0.974896) (13,0.966237)};
    \addplot[suffixfilter, forget plot] coordinates {(1,0.998226) (2,0.935494) (3,0.846663) (4,0.781305) (5,0.714849) (7,0.639386) (9,0.58155) (11,0.531369) (13,0.455389) (15,0.344893) (17,0.347067) (20,0.213693)};
    \addplot[gottliebreinert, forget plot] coordinates {(1,1.00171) (2,1.00388) (3,0.985065) (4,1.03263) (5,1.05354) (7,1.08562) (9,0.942732) (11,0.567792) (13,0.240911) (15,0.100272) (17,0.0570437) (20,0.0251027)};
    \nextgroupplot[title={$m = 160$}, xmin=0.8, xmax=47.5, xtick={1,2,5,10,20}, xticklabels={{1},{2},{5},{10},{20}}, minor xtick={3,4,6,7,8,9,30,40}, ylabel={relative throughput}]
    \draw[black!45, dashed, thick] (axis cs:0.5,1) -- (axis cs:2000,1);
    \addplot[minuscheme, forget plot] coordinates {(1,1.00117) (2,0.995454) (3,1.07823) (4,1.15162) (5,1.21498) (7,1.4518)};
    \addplot[greedyscheme, forget plot] coordinates {(9,1.0042) (11,0.982921) (13,0.976295)};
    \addplot[suffixfilter, forget plot] coordinates {(1,1.00314) (2,0.933654) (3,0.839465) (4,0.774156) (5,0.713108) (7,0.631631) (9,0.572907) (11,0.532991) (13,0.501521) (15,0.481496) (17,0.461034) (20,0.44232) (24,0.418706) (28,0.393458) (32,0.34865) (38,0.339124)};
    \addplot[gottliebreinert, forget plot] coordinates {(1,1.00482) (2,1.01288) (3,0.9725) (4,1.0119) (5,1.04296) (7,1.10897) (9,1.15426) (11,1.18657) (13,1.21943) (15,1.23179) (17,1.18812) (20,1.0205) (24,0.612625) (28,0.261129) (32,0.109165) (38,0.0452692)};
    \nextgroupplot[title={$m = 320$}, xmin=0.8, xmax=155.133, xtick={1,3,10,30,100}, xticklabels={{1},{3},{10},{30},{100}}, minor xtick={2,4,5,6,7,8,9,20,40,50,60,70,80,90}]
    \draw[black!45, dashed, thick] (axis cs:0.5,1) -- (axis cs:2000,1);
    \addplot[minuscheme, forget plot] coordinates {(1,0.999903) (2,0.994579) (3,1.08711) (4,1.15193) (5,1.20841) (7,1.43532)};
    \addplot[greedyscheme, forget plot] coordinates {(9,1.0133) (11,0.988899) (13,0.979796)};
    \addplot[suffixfilter, forget plot] coordinates {(1,0.999896) (2,0.933416) (3,0.841189) (4,0.777984) (5,0.722086) (7,0.639908) (9,0.581207) (11,0.53728) (13,0.503699) (15,0.482895) (17,0.41743) (20,0.438815) (24,0.415503) (28,0.394577) (32,0.382849) (38,0.367407) (42,0.360954) (48,0.350942) (56,0.339095) (64,0.32239) (80,0.267854)};
    \addplot[gottliebreinert, forget plot] coordinates {(1,1.00145) (2,1.00791) (3,0.965464) (4,1.00406) (5,1.04191) (7,1.10759) (9,1.15216) (11,1.17178) (13,1.19498) (15,1.20711) (17,1.22021) (20,1.23814) (24,1.23061) (28,1.20117) (32,1.17817) (38,1.10511) (42,1.00293) (48,0.749625) (56,0.376712) (64,0.172997) (80,0.0410607)};
    \nextgroupplot[title={$m = 640$}, xmin=0.8, xmax=35, xtick={1,2,5,10,20}, xticklabels={{1},{2},{5},{10},{20}}, minor xtick={3,4,6,7,8,9,30}]
    \draw[black!45, dashed, thick] (axis cs:0.5,1) -- (axis cs:2000,1);
    \addplot[minuscheme, forget plot] coordinates {(1,0.999091) (2,0.992229) (3,1.08969) (4,1.16597) (5,1.19282) (7,1.40444)};
    \addplot[greedyscheme, forget plot] coordinates {(9,0.973111) (11,0.960733) (13,0.959054)};
    \addplot[suffixfilter, forget plot] coordinates {(1,1.00045) (2,0.935256) (3,0.847758) (4,0.797249) (5,0.732545) (7,0.646053) (9,0.57852) (11,0.536046) (13,0.506018) (15,0.481772) (17,0.462826) (20,0.436932) (24,0.417378) (28,0.399805)};
    \addplot[gottliebreinert, forget plot] coordinates {(1,1.00486) (2,1.00826) (3,0.96643) (4,1.00718) (5,1.03405) (7,1.09686) (9,1.11755) (11,1.15553) (13,1.16911) (15,1.19904) (17,1.21399) (20,1.22873) (24,1.24545) (28,1.25241)};
    \nextgroupplot[title={$m = 1{,}280$}, xmin=0.8, xmax=8.75, xtick={1,2,5}, xticklabels={{1},{2},{5}}, minor xtick={3,4,6,7,8}, xlabel={$k$}]
    \draw[black!45, dashed, thick] (axis cs:0.5,1) -- (axis cs:2000,1);
    \addplot[minuscheme, forget plot] coordinates {(1,0.9992) (2,0.992038) (3,1.09434) (4,1.18467) (5,1.18953) (7,1.39191)};
    \addplot[suffixfilter, forget plot] coordinates {(1,1.00467) (2,0.938874) (3,0.858486) (4,0.785674) (5,0.77416) (7,0.687932)};
    \addplot[gottliebreinert, forget plot] coordinates {(1,1.01002) (2,1.00716) (3,0.973559) (4,1.02225) (5,1.03756) (7,1.08775)};
    \nextgroupplot[title={$m = 2{,}560$}, xmin=0.8, xmax=5.5125, xtick={1,2,5}, xticklabels={{1},{2},{5}}, minor xtick={3,4}, xlabel={$k$}]
    \draw[black!45, dashed, thick] (axis cs:0.5,1) -- (axis cs:2000,1);
    \addplot[minuscheme, forget plot] coordinates {(1,0.999916) (2,0.999766) (3,1.0848) (4,1.1735)};
    \addplot[suffixfilter, forget plot] coordinates {(1,1.00015) (2,0.953214) (3,0.857588) (4,0.852779)};
    \addplot[gottliebreinert, forget plot] coordinates {(1,1.00423) (2,1.02049) (3,0.957944) (4,1.01275)};
    \nextgroupplot[title={$m = 5{,}120$}, xmin=0.8, xmax=5.5125, xtick={1,2,5}, xticklabels={{1},{2},{5}}, minor xtick={3,4}, xlabel={$k$}]
    \draw[black!45, dashed, thick] (axis cs:0.5,1) -- (axis cs:2000,1);
    \addplot[minuscheme, forget plot] coordinates {(1,1.00017) (2,0.990302) (3,1.10037) (4,1.18516)};
    \addplot[suffixfilter, forget plot] coordinates {(1,1.0005) (2,0.953662) (3,0.862659) (4,0.853144)};
    \addplot[gottliebreinert, forget plot] coordinates {(1,1.00357) (2,1.01359) (3,0.967302) (4,0.99223)};
    \nextgroupplot[title={$m = 10{,}240$}, xmin=0.8, xmax=2.5, xtick={1,2}, xticklabels={{1},{2}}, minor xtick={}, xlabel={$k$}, legend style={at={(1.5000,0.5)}, anchor=center, font=\footnotesize}, legend cell align=left]
    \addlegendimage{black!45, dashed, thick}
    \addlegendentry{balance}
    \addlegendimage{minuscheme}
    \addlegendentry{minU}
    \addlegendimage{greedyscheme}
    \addlegendentry{greedy}
    \addlegendimage{suffixfilter}
    \addlegendentry{suffix filter}
    \addlegendimage{gottliebreinert}
    \addlegendentry{GR}
    \draw[black!45, dashed, thick] (axis cs:0.5,1) -- (axis cs:2000,1);
    \addplot[minuscheme, forget plot] coordinates {(1,0.998383) (2,0.982476)};
    \addplot[suffixfilter, forget plot] coordinates {(1,0.998977) (2,0.955006)};
    \addplot[gottliebreinert, forget plot] coordinates {(1,0.991836) (2,1.01428)};
  \end{groupplot}
\end{tikzpicture}
  \caption{The relative throughput as in \cref{fig:relative}, for the Hamming distance, sars2 and each pattern length $m$.}
  \label{fig:per-m-sars2}
\end{figure}

\begin{figure}[H]
  \centering
  \input{charts/relative-dewiki}
  \caption{The relative throughput as in \cref{fig:relative}, for the Hamming distance, dewiki and each pattern length $m$.}
  \label{fig:per-m-dewiki}
\end{figure}

\begin{figure}[H]
  \centering
  \input{charts/relative-edit-chr19}
  \caption{The relative throughput as in \cref{fig:relative}, for the edit distance, chr19 and each pattern length $m$.}
  \label{fig:per-m-edit-chr19}
\end{figure}

\begin{figure}[H]
  \centering
  \begin{tikzpicture}
  \begin{groupplot}[group style={group size=4 by 3, horizontal sep=0pt, vertical sep=25pt, yticklabels at=edge left},
      scale only axis, width=0.2199\linewidth, height=0.155\linewidth, xmode=log, ymode=log, log basis x=10,
      ymin=0.0416604, ymax=3.03375, ytick={0.05,0.1,0.2,0.5,1,2}, yticklabels={{0.05},{0.1},{0.2},{0.5},{1},{2}}, minor ytick={0.06,0.07,0.08,0.09,0.3,0.4,0.6,0.7,0.8,0.9,3}, x tick label style={font=\scriptsize}]
    \nextgroupplot[title={$m = 10$}, xmin=0.8, xmax=2.5, xtick={1,2}, xticklabels={{1},{2}}, minor xtick={}]
    \draw[black!45, dashed, thick] (axis cs:0.5,1) -- (axis cs:2000,1);
    \addplot[minuscheme, forget plot] coordinates {(1,0.998282) (2,0.961406)};
    \addplot[suffixfilter, forget plot] coordinates {(1,0.997631) (2,1.01663)};
    \addplot[gottliebreinert, forget plot] coordinates {(1,1.00249) (2,1.04788)};
    \nextgroupplot[title={$m = 20$}, xmin=0.8, xmax=6.25, xtick={1,2,5}, xticklabels={{1},{2},{5}}, minor xtick={3,4,6}]
    \draw[black!45, dashed, thick] (axis cs:0.5,1) -- (axis cs:2000,1);
    \addplot[minuscheme, forget plot] coordinates {(1,0.995248) (2,0.779688) (3,1.31018) (4,1.04627) (5,1.09215)};
    \addplot[suffixfilter, forget plot] coordinates {(1,0.991438) (2,0.981266) (3,0.537976) (4,0.36901) (5,0.817898)};
    \addplot[gottliebreinert, forget plot] coordinates {(1,0.993782) (2,1.01545) (3,0.698381) (4,0.498196) (5,0.446109)};
    \nextgroupplot[title={$m = 40$}, xmin=0.8, xmax=11.8125, xtick={1,2,5,10}, xticklabels={{1},{2},{5},{10}}, minor xtick={3,4,6,7,8,9}]
    \draw[black!45, dashed, thick] (axis cs:0.5,1) -- (axis cs:2000,1);
    \addplot[minuscheme, forget plot] coordinates {(1,1.0075) (2,0.994704) (3,1.01775) (4,1.00945) (5,1.05211) (7,1.02292)};
    \addplot[greedyscheme, forget plot] coordinates {(9,1.08385)};
    \addplot[suffixfilter, forget plot] coordinates {(1,1.00679) (2,0.961225) (3,0.959931) (4,0.896637) (5,0.747005) (7,0.291544) (9,0.150049)};
    \addplot[gottliebreinert, forget plot] coordinates {(1,0.993) (2,1.01833) (3,1.02458) (4,0.878778) (5,0.495734) (7,0.113408) (9,0.0479095)};
    \nextgroupplot[title={$m = 80$}, xmin=0.8, xmax=24.5995, xtick={1,2,5,10,20}, xticklabels={{1},{2},{5},{10},{20}}, minor xtick={3,4,6,7,8,9}]
    \draw[black!45, dashed, thick] (axis cs:0.5,1) -- (axis cs:2000,1);
    \addplot[minuscheme, forget plot] coordinates {(1,0.998103) (2,1.0003) (3,1.02964) (4,0.997315) (5,1.00849) (7,0.95991)};
    \addplot[greedyscheme, forget plot] coordinates {(9,1.12813) (11,1.08553) (13,1.21308)};
    \addplot[suffixfilter, forget plot] coordinates {(1,0.999741) (2,0.945846) (3,0.963484) (4,0.921062) (5,0.844309) (7,0.702092) (9,0.633842) (11,0.643652) (13,0.692494) (15,0.556572) (17,0.733491)};
    \addplot[gottliebreinert, forget plot] coordinates {(1,1.00208) (2,1.02181) (3,1.09642) (4,1.19) (5,1.26748) (7,1.37303) (9,1.37784) (11,0.934669) (13,0.570991) (15,0.27439) (17,0.272126)};
    \nextgroupplot[title={$m = 160$}, xmin=0.8, xmax=24.5995, xtick={1,2,5,10,20}, xticklabels={{1},{2},{5},{10},{20}}, minor xtick={3,4,6,7,8,9}, ylabel={relative throughput}]
    \draw[black!45, dashed, thick] (axis cs:0.5,1) -- (axis cs:2000,1);
    \addplot[minuscheme, forget plot] coordinates {(1,1.00101) (2,0.999154) (3,1.02286) (4,0.999433) (5,1.00955) (7,0.965066)};
    \addplot[greedyscheme, forget plot] coordinates {(9,1.08628) (11,1.04712) (13,1.06132)};
    \addplot[suffixfilter, forget plot] coordinates {(1,1.0007) (2,0.965065) (3,0.95707) (4,0.936377) (5,0.886935) (7,0.754312) (9,0.645042) (11,0.599934) (13,0.594993) (15,0.593042) (17,0.640121)};
    \addplot[gottliebreinert, forget plot] coordinates {(1,0.996167) (2,1.02025) (3,1.11499) (4,1.23657) (5,1.33558) (7,1.4583) (9,1.60172) (11,1.75496) (13,1.97804) (15,2.13087) (17,2.63804)};
    \nextgroupplot[title={$m = 320$}, xmin=0.8, xmax=18.75, xtick={1,2,5,10}, xticklabels={{1},{2},{5},{10}}, minor xtick={3,4,6,7,8,9}]
    \draw[black!45, dashed, thick] (axis cs:0.5,1) -- (axis cs:2000,1);
    \addplot[minuscheme, forget plot] coordinates {(1,1.00239) (2,0.99819) (3,1.02235) (4,1.01364) (5,1.04431) (7,0.947651)};
    \addplot[greedyscheme, forget plot] coordinates {(9,1.12993) (11,1.05632) (13,1.06754)};
    \addplot[suffixfilter, forget plot] coordinates {(1,1.00065) (2,0.962796) (3,0.957964) (4,0.949277) (5,0.913648) (7,0.8082) (9,0.701961) (11,0.633084) (13,0.607501) (15,0.589402)};
    \addplot[gottliebreinert, forget plot] coordinates {(1,1.00059) (2,1.02624) (3,1.11764) (4,1.25548) (5,1.37425) (7,1.49901) (9,1.62094) (11,1.67878) (13,1.8292) (15,1.98336)};
    \nextgroupplot[title={$m = 640$}, xmin=0.8, xmax=13.75, xtick={1,2,5,10}, xticklabels={{1},{2},{5},{10}}, minor xtick={3,4,6,7,8,9}]
    \draw[black!45, dashed, thick] (axis cs:0.5,1) -- (axis cs:2000,1);
    \addplot[minuscheme, forget plot] coordinates {(1,1.00115) (2,0.993988) (3,1.01634) (4,1.03422) (5,1.0579) (7,0.961408)};
    \addplot[greedyscheme, forget plot] coordinates {(9,1.12503) (11,1.03636)};
    \addplot[suffixfilter, forget plot] coordinates {(1,1.00152) (2,0.962761) (3,0.951635) (4,0.950853) (5,0.937328) (7,0.847368) (9,0.753208) (11,0.668816)};
    \addplot[gottliebreinert, forget plot] coordinates {(1,1.00761) (2,1.00978) (3,1.10246) (4,1.24508) (5,1.38646) (7,1.51241) (9,1.60538) (11,1.54513)};
    \nextgroupplot[title={$m = 1{,}280$}, xmin=0.8, xmax=6.25, xtick={1,2,5}, xticklabels={{1},{2},{5}}, minor xtick={3,4,6}, xlabel={$k$}]
    \draw[black!45, dashed, thick] (axis cs:0.5,1) -- (axis cs:2000,1);
    \addplot[minuscheme, forget plot] coordinates {(1,0.999728) (2,0.993532) (3,1.01227) (4,1.04387) (5,1.05675)};
    \addplot[suffixfilter, forget plot] coordinates {(1,0.996074) (2,0.962135) (3,0.937245) (4,0.952441) (5,0.929989)};
    \addplot[gottliebreinert, forget plot] coordinates {(1,1.00507) (2,1.0175) (3,1.02237) (4,1.21664) (5,1.31306)};
    \nextgroupplot[title={$m = 2{,}560$}, xmin=0.8, xmax=3.75, xtick={1,2}, xticklabels={{1},{2}}, minor xtick={3}, xlabel={$k$}]
    \draw[black!45, dashed, thick] (axis cs:0.5,1) -- (axis cs:2000,1);
    \addplot[minuscheme, forget plot] coordinates {(1,0.995048) (2,0.993724) (3,1.02225)};
    \addplot[suffixfilter, forget plot] coordinates {(1,0.999481) (2,0.962824) (3,0.927089)};
    \addplot[gottliebreinert, forget plot] coordinates {(1,0.987975) (2,1.01557) (3,1.05991)};
    \nextgroupplot[title={$m = 5{,}120$}, xmin=0.8, xmax=2.5, xtick={1,2}, xticklabels={{1},{2}}, minor xtick={}, xlabel={$k$}]
    \draw[black!45, dashed, thick] (axis cs:0.5,1) -- (axis cs:2000,1);
    \addplot[minuscheme, forget plot] coordinates {(1,1.0367) (2,0.989253)};
    \addplot[suffixfilter, forget plot] coordinates {(1,1.05203) (2,0.967707)};
    \addplot[gottliebreinert, forget plot] coordinates {(1,1.04771) (2,1.01833)};
    \nextgroupplot[title={$m = 10{,}240$}, xmin=0.8, xmax=2.5, xtick={1,2}, xticklabels={{1},{2}}, minor xtick={}, xlabel={$k$}, legend style={at={(1.5000,0.5)}, anchor=center, font=\footnotesize}, legend cell align=left]
    \addlegendimage{black!45, dashed, thick}
    \addlegendentry{balance}
    \addlegendimage{minuscheme}
    \addlegendentry{minU}
    \addlegendimage{greedyscheme}
    \addlegendentry{greedy}
    \addlegendimage{suffixfilter}
    \addlegendentry{suffix filter}
    \addlegendimage{gottliebreinert}
    \addlegendentry{GR}
    \draw[black!45, dashed, thick] (axis cs:0.5,1) -- (axis cs:2000,1);
    \addplot[minuscheme, forget plot] coordinates {(1,1.00725) (2,0.988228)};
    \addplot[suffixfilter, forget plot] coordinates {(1,1.00691) (2,0.962907)};
    \addplot[gottliebreinert, forget plot] coordinates {(1,1.01539) (2,1.01085)};
  \end{groupplot}
\end{tikzpicture}
  \caption{The relative throughput as in \cref{fig:relative}, for the edit distance, sars2 and each pattern length $m$.}
  \label{fig:per-m-edit-sars2}
\end{figure}

\begin{figure}[H]
  \centering
  \input{charts/relative-edit-dewiki}
  \caption{The relative throughput as in \cref{fig:relative}, for the edit distance, dewiki and each pattern length $m$.}
  \label{fig:per-m-edit-dewiki}
\end{figure}

\end{document}